\documentclass[aps,prd,reprint,nofootinbib,citeautoscript]{revtex4-2}

\usepackage{mathrsfs,bm,amsmath,amssymb}
\usepackage[colorlinks=true,linkcolor=blue,citecolor=blue,urlcolor=blue]{hyperref}

\newcommand{\dd}{\mathrm{d}}

\begin{document}

\title{Thermodynamic properties of equal-rotating four-charge AdS black holes in five-dimensional $STU-W^2U$ gauged supergravity}

\author{Di Wu$^{1,2}$}
\email{wdcwnu@163.com, d277wu@uwaterloo.ca}

\author{Xiao-Dan Zhu$^1$}
\email{zxdcwnu@163.com}

\author{Shuang-Qing Wu$^1$}
\email{sqwu@cwnu.edu.cn}

\affiliation{$^1$School of Physics and Astronomy, China West Normal University,
Nanchong, Sichuan 637002, People's Republic of China \\
$^2$Department of Physics and Astronomy, University of Waterloo, Waterloo, Ontario N2L 3G1, Canada}

\date{\today}

\begin{abstract}
In this paper, we examine the thermodynamics of the equal-rotating four-charge AdS black hole in five-dimensional $\mathcal N=2$ $STU-W^2U$ gauged supergravity. The conserved charges and associated thermodynamic quantities are determined, and the extended first law and Smarr relation are shown to hold when the cosmological constant is treated as a thermodynamic pressure. A universal entropy product relation emerges that is independent of the black hole mass and depends only on the four electric charges, the angular momentum, and the gauge coupling constant. In particular, the fourth electric charge modifies the charge dependence of this relation relative to the corresponding three-charge case. At extremality, the BPS mass-saturation condition admits two parameter branches, but only one corresponds to a regular extremal black hole with a finite-area horizon. For this branch, the entropy can be expressed solely in terms of the physical conserved charges, which must satisfy a nonlinear constraint.
\end{abstract}

\maketitle

\section{Introduction}
\label{sec:introduction}
Black holes in anti-de Sitter (AdS) spacetime exhibit a rich variety of thermodynamic properties that distinguish them from their asymptotically flat counterparts~\cite{CMP87-577,PRD60-064018,JHEP0712033}. The presence of a negative cosmological constant gives rise to nontrivial thermodynamic phase structures~\cite{CMP87-577,PRD60-064018,JHEP0712033}, while treating it as a thermodynamic pressure allows the black hole mass to be interpreted as enthalpy in an extended phase space~\cite{CQG26-195011,PRD84-024037}. Another remarkable feature of charged rotating AdS black holes is that, in many known cases, the product of the entropies associated with the roots of the horizon equation is independent of the black hole mass~\cite{PRL106-121301,PRD88-044046}. In certain extremal AdS configurations, saturation of a BPS mass bound can impose additional constraints among conserved charges and allow the entropy to be expressed in terms of these charges~\cite{JHEP0717106,JHEP0919079,JHEP1019062}. These findings motivate further investigations into how such thermodynamic properties depend on the gauge field content and couplings of the underlying gravitational theory.

The five-dimensional $\mathcal N=2$ STU model of gauged supergravity admits charged AdS black hole solutions characterized by three independent electric charge parameters~\cite{NPB553-317,PRD70-081502}. Among its rotating solutions, a nonextremal black hole with three independent electric charge parameters and equal angular momenta was constructed first~\cite{PRD70-081502}. Subsequent work allowed two independent rotation parameters while retaining a restricted charge configuration in which two charge parameters are equal and the third is generally different~\cite{PRD72-041901}, before the general nonextremal AdS solution with three independent electric charge parameters and two unequal rotation parameters was obtained~\cite{PLB707-286}. Thermodynamic analyses accompanied these developments: the conserved mass, angular momenta, and electric charges were determined, and the first law was verified for rotating black holes in gauged supergravity~\cite{hep-th0504080,PLB707-286}. These developments provide a natural starting point for exploring extensions of the STU model with richer gauge field structures and their associated black hole thermodynamics.

The five-dimensional $\mathcal N=2$ $STU-W^2U$ supergravity model extends the conventional STU model by adding an additional vector multiplet, thereby allowing for black hole solutions with four independent electric charge parameters~\cite{CQG29-085006}. Static nonextremal black holes with four independent electric charge parameters were first constructed in asymptotically flat spacetime and subsequently extended to asymptotically AdS and squashed Kaluza-Klein configurations~\cite{JHEP0226252,EPJC86-187,EPJC86-635}. The thermodynamic properties of these static solutions have also been studied in their respective settings, including the first law and Smarr relation for the asymptotically flat and squashed Kaluza-Klein cases, as well as a detailed thermodynamic and topological analysis of the AdS solution~\cite{JHEP0226252,EPJC86-635,EPJC86-187}. For the static AdS solution, the phase structure has been further explored with all four physical electric charges held fixed, revealing a rich phase diagram and supercritical behavior~\cite{2611.05624}. More recently, an equal-rotating four-charge black hole solution was constructed in the asymptotically flat case, together with its AdS generalization and a squashed Kaluza-Klein extension~\cite{2612.00769}. The thermodynamics of the asymptotically flat equal-rotating solution has also been investigated, yielding an exact extremal entropy relation involving all four electric charges and angular momentum, as well as a correspondence between the Euclidean on-shell actions of its two branches~\cite{2612.00769}. The thermodynamic properties of the corresponding equal-rotating AdS solution, however, have not yet been systematically investigated.

Motivated by this gap, we present a systematic thermodynamic analysis of the equal-rotating four-charge AdS black hole in five-dimensional $\mathcal N=2$ $STU-W^2U$ gauged supergravity. In particular, we establish a universal mass-independent entropy product determined by the four electric charges, the angular momentum, and the gauge coupling constant, and derive an explicit entropy formula together with a nonlinear constraint among the conserved charges for the regular extremal branch satisfying the BPS mass-saturation condition.

The paper is organized as follows. Section~\ref{sec:solution} reviews the five-dimensional $\mathcal N=2$ $STU-W^2U$ gauged supergravity model and presents the equal-rotating four-charge AdS black hole solution in a relatively simple form that facilitates the analysis of its thermodynamic properties. Section~\ref{sec:thermodynamics} discusses the thermodynamic properties of the solution, including the conserved charges, the extended first law, and the Smarr relation. Section~\ref{sec:entropy-product} is devoted to the entropy product relation. Section~\ref{sec:extremal-bps} investigates the extremal and BPS limits. Finally, Sec.~\ref{sec:conclusions} summarizes our results and discusses possible directions for future work.

\section{Equal-rotating four-charge AdS black hole solution}
\label{sec:solution}
We first specify the five-dimensional $\mathcal N=2$, $STU-W^2U$ gauged supergravity theory and then present the equal-rotating four-charge AdS black hole solution of Ref.~\cite{2612.00769} in a form suited to the thermodynamic analysis below. The scalar geometry of five-dimensional $\mathcal N=2$ supergravity is governed by a cubic constraint~\cite{NPB242-244,PLB293-94}. For the model with three vector multiplets considered here~\cite{CQG29-085006}, the constraint is specified by the prepotential $\mathscr C=[X^1X^2-(X^4)^2]X^3=1$. The bosonic action, with the normalization of Refs.~\cite{JHEP0226252,EPJC86-187,2612.00769}, reads
\begin{align}
I={}&\frac{1}{16\pi}\int \dd^5x\,\bigg\{
\sqrt{-g}\bigg[R-3(\partial\varphi_1)^2 -\alpha(\partial\varphi_2)^2
\notag\\
&-\frac{(\partial\alpha)^2}{4\alpha(\alpha-1)}
-\frac{\alpha}{4}e^{-2\varphi_1-2\varphi_2}F_1^2
-\frac{\alpha}{4}e^{-2\varphi_1+2\varphi_2}F_2^2\notag\\
&-\frac14 e^{4\varphi_1}F_3^2
-\frac{2\alpha-1}{2}e^{-2\varphi_1}F_4^2
-\frac{\alpha-1}{2}e^{-2\varphi_1}F_1F_2\notag\\
&+\sqrt{\alpha(\alpha-1)}e^{-2\varphi_1-\varphi_2}F_1F_4\notag\\
&+\sqrt{\alpha(\alpha-1)}e^{-2\varphi_1+\varphi_2}F_2F_4\notag\\
&+4g_0^2\left[e^{2\varphi_1}+\sqrt\alpha e^{-\varphi_1}
(e^{\varphi_2}+e^{-\varphi_2})\right]\bigg]\notag\\
&-\frac14\epsilon^{\mu\nu\rho\sigma\lambda}
\left(F_{1\mu\nu}F_{2\rho\sigma}-F_{4\mu\nu}F_{4\rho\sigma}\right)
 A_{3\lambda}\bigg\},\label{eq:action}
\end{align}
where $g=\det(g_{\mu\nu})$, the five-dimensional Newton constant has been set to unity, $g_0=1/\ell$ is the gauge coupling constant related to the cosmological constant by $\Lambda=-6g_0^2$, and $F_I=\dd A_I$ ($I=1,2,3,4$) are the four Abelian field strengths. We use $F_IF_J=F_{I\mu\nu}F_J^{\mu\nu}$, and the Levi-Civita symbol (tensor density) has the orientation of Ref.~\cite{2612.00769}. The three scalar fields $(\varphi_1,\varphi_2,\alpha)$ parametrize the very special geometry through
\begin{align}
X^1&=\sqrt\alpha e^{\varphi_1+\varphi_2}, \qquad
X^2=\sqrt\alpha e^{\varphi_1-\varphi_2},\notag\\
X^3&=e^{-2\varphi_1}, \qquad
X^4=\sqrt{\alpha-1}e^{\varphi_1}.
\end{align}

The AdS extension of the asymptotically flat equal-rotating solution was obtained in Ref.~\cite{2612.00769} by modifying its radial metric function and adding a term proportional to $g_0^2\dd t^2$, without changing the gauge potentials or scalar fields. Completing the square in the time and Hopf-fiber directions, we present the metric, gauge potentials, and scalar fields in the following form. The metric reads
\begin{align}
\dd s^2={}&-\frac{\widehat W V_{g_0}}{B}\dd t^2+\frac{\widehat W r^2}{V_{g_0}}\dd r^2+\frac{\widehat W}{4}\dd\Omega_2^2\notag\\
&+\frac{B}{4\widehat W^2}\left(\sigma_3-\frac{2aH}{B}\dd t\right)^2.\label{eq:metric}
\end{align}
The four gauge potentials are
\begin{align}
A_1&=\frac{p_1Z_2-p_4q_4}{D}\dd t+\frac{a(w_1Z_2-w_4q_4)}{2D}\sigma_3,\notag\\
A_2&=\frac{p_2Z_1-p_4q_4}{D}\dd t+\frac{a(w_2Z_1-w_4q_4)}{2D}\sigma_3,\notag\\
A_3&=\frac{p_3}{Z_3}\dd t+\frac{aw_3}{2Z_3}\sigma_3,\notag\\
A_4&=\frac{q_4p_2-Z_2p_4}{D}\dd t+\frac{a(q_4w_2-Z_2w_4)}{2D}\sigma_3,
\label{eq:gauge}
\end{align}
and the scalar fields are given by
\begin{align}
\varphi_1&=\frac16\ln\frac{Z_3^2}{D},\quad
\varphi_2=\frac12\ln\frac{Z_2}{Z_1}, \quad
\alpha=\frac{Z_1Z_2}{D}.
\end{align}

We use the following angular one-form and metric on the unit two-sphere:
\begin{align}
\sigma_3&=\dd\psi+\cos\theta\dd\varphi, \qquad
\dd\Omega_2^2=\dd\theta^2+\sin^2\theta\dd\varphi^2,
\end{align}
with $0\leq\theta\leq\pi$, $\varphi\sim\varphi+2\pi$, and $\psi\sim\psi+4\pi$. The radial functions are defined by
\begin{align}
Z_i&=r^2+q_i\quad(i=1,2,3),\notag\\
D&=Z_1Z_2-q_4^2,\qquad \widehat W=(DZ_3)^{1/3},\notag\\
F&=r^4-2mr^2,\qquad V_0=F+2ma^2,\notag\\
H&=h_2r^2-h_0, \quad V_{g_0}=V_0+g_0^2B,\notag\\
B&=DZ_3+a^2(2mZ_3-w_3^2).
\label{eq:functions}
\end{align}
The solution is parametrized by the mass parameter $m$, the rotation parameter $a$, and four electric charge parameters $q_I$. The coefficients $p_I$ encode the electric charges, while $h_0$, $h_2$, and $w_I$ are fixed by the mass and charge parameters as specified below. To express these coefficients, introduce the symmetric charge matrices
\begin{equation}
\bm q=\begin{pmatrix}q_1&q_4\\q_4&q_2\end{pmatrix},\qquad
\bm p=\begin{pmatrix}p_1&p_4\\p_4&p_2\end{pmatrix}
\end{equation}
which satisfy
\begin{equation}
[\bm p,\bm q]=0,\qquad \bm p^2=\bm q^2+2m\bm q,
\end{equation}
We consider the sector $m>0$, $q_3>0$, and positive-definite $\bm q$, and choose $p_3=\sqrt{q_3(q_3+2m)}$. Without loss of generality we take $q_4\geq0$. Introducing
\begin{align}
\delta&=\sqrt{(q_1-q_2)^2+4q_4^2},\notag\\
\lambda_\pm&=\frac12(q_1+q_2\pm\delta),\notag\\
u_\pm&=\sqrt{\lambda_\pm(\lambda_\pm+2m)},
\end{align}
the two branches with eigenvalues $u_+$ and $\eta u_-$ of $\bm p$ can be written as
\begin{equation}
\bm p_\eta=\frac{u_+}{\delta}(\bm q-\lambda_-\bm 1)
+\eta\frac{u_-}{\delta}(\lambda_+\bm 1-\bm q),\label{eq:branches}
\end{equation}
where $\eta=\pm1$. Equation~\eqref{eq:branches} is written for $\delta>0$. When $\delta=0$, the $\eta=+1$ branch is defined by continuity, whereas the $\eta=-1$ branch requires a choice of eigenbasis.

Having specified the charge parameters in both branches, we can now give the coefficients entering the metric and gauge potentials. Defining $\mathcal Q=\det\bm q$ and $\mathcal P=\det\bm p$, these coefficients read
\begin{align}
h_0&=\sqrt{2m\mathcal Q q_3},\quad h_2=\frac{\mathcal Qq_3-\mathcal Pp_3}{h_0},\notag\\
w_1&=\frac{p_3(p_2q_1-p_4q_4)-q_3(p_1q_2-p_4q_4)}{h_0},\notag\\
w_2&=\frac{p_3(p_1q_2-p_4q_4)-q_3(p_2q_1-p_4q_4)}{h_0},\notag\\
w_3&=\frac{\mathcal Pq_3-\mathcal Qp_3}{h_0},\notag\\
w_4&=\frac{(p_3+q_3)(q_4p_1-q_1p_4)}{h_0}.
\end{align}
Although the two branches have the same warp factor at fixed seed parameters, their different values of $H$ and $B$ lead to different AdS horizon functions $V_{g_0}$.

The equivalence of Eq.~\eqref{eq:metric} to the metric given in Ref.~\cite{2612.00769} follows from the identity
\begin{equation}
FB=DZ_3 V_0-a^2H^2.\label{eq:identity}
\end{equation}
In particular, the form \eqref{eq:metric} makes the horizon area and the angular velocity readily accessible, and avoids apparent poles at $F=0$.

Several known solutions are recovered in appropriate limits. Setting $g_0=0$ gives the asymptotically flat equal-rotating four-charge black hole~\cite{2612.00769}, while setting $a=0$ gives the static four-charge AdS black hole (in the corresponding charge sector)~\cite{EPJC86-187}. In the positive branch, setting $q_4=p_4=0$ yields the equal-rotating three-charge AdS solution of the $U(1)^3$ gauged supergravity~\cite{PRD70-081502}.

The event horizon of a regular black hole lies at the largest positive root $r_+$ of $V_{g_0}(r)=0$. The form \eqref{eq:metric} also allows one to establish a sufficient condition for the absence of closed timelike curves in the exterior. In the above charge sector $D$, $Z_i$, and $\widehat W$ are positive for $r\geq0$, and
\begin{equation}
\frac{\partial B}{\partial(r^2)}=(Z_1+Z_2)Z_3+D+2ma^2>0.
\end{equation}
Thus, if $B_+=B(r_+)>0$, then $B>0$ throughout the exterior. Since $V_{g_0}>0$ for $r>r_+$, the inverse metric component
\begin{equation}
g^{tt}=-\frac{B}{\widehat W V_{g_0}}<0
\end{equation}
shows that $t$ is a time function throughout the exterior. The exterior is therefore stably causal and contains no closed causal curves. In the following sections, we consider regular horizons satisfying these conditions.

\section{Black hole thermodynamics}
\label{sec:thermodynamics}
The Bekenstein-Hawking entropy is one quarter of the area of the event horizon. Using the metric \eqref{eq:metric} and the ranges of the angular coordinates, we obtain
\begin{equation}
S=\frac14\int_{r=r_+}\sqrt{\det h_{ij}}\,\dd^3x
=\frac{\pi^2}{2}\sqrt{B_+},\label{eq:entropy}
\end{equation}
where $h_{ij}$ is the induced metric on a spatial cross section of the horizon. Hereafter, a subscript $+$ denotes evaluation at $r=r_+$.

Since the angular velocity vanishes at infinity, the angular velocity of the horizon relative to a nonrotating frame at infinity is given by
\begin{equation}
\Omega=-\left.\frac{g_{t\psi}}{g_{\psi\psi}}\right|_{r=r_+}
=\frac{2aH_+}{B_+}.\label{eq:omega}
\end{equation}
The corresponding null generator of the horizon is $\chi=\partial_t+\Omega\partial_\psi$. From the surface gravity $\kappa$ associated with this Killing vector, the Hawking temperature is obtained as
\begin{equation}
T=\frac{\kappa}{2\pi}=\frac{V_{g_0}'(r_+)}{4\pi r_+\sqrt{B_+}},\label{eq:temperature}
\end{equation}
where a prime denotes differentiation with respect to $r$.

Performing the Gauss-law flux integrals at infinity and adopting the same charge normalization as in Refs.~\cite{EPJC86-187,2612.00769}, we obtain the four electric charges
\begin{equation}
Q_I=\frac{\pi}{4}p_I,\qquad I=1,2,3,4.\label{eq:charges}
\end{equation}
The corresponding electric potentials are given by the difference in the contraction of the gauge potentials with the horizon generator between the horizon and infinity,
\begin{equation}
\Phi_I=\left.\chi^\mu A_{I\mu}\right|_{r=r_+}
-\left.\chi^\mu A_{I\mu}\right|_{r\to\infty}.
\end{equation}
Since all four gauge potentials vanish at infinity, Eq.~\eqref{eq:gauge} yields
\begin{align}
\Phi_1&=\frac{\widehat p_1Z_{2+}-\widehat p_4q_4}{D_+}, \quad
\Phi_2=\frac{\widehat p_2Z_{1+}-\widehat p_4q_4}{D_+},\notag\\
\Phi_3&=\frac{\widehat p_3}{Z_{3+}},\qquad
\Phi_4=\frac{q_4\widehat p_2-Z_{2+}\widehat p_4}{D_+},\label{eq:potentials}
\end{align}
where $\widehat p_I=p_I+a\Omega w_I/2$.

To calculate the mass, we employ the Ashtekar-Magnon-Das (AMD) conformal completion method~\cite{CQG1-L39,CQG17-L17,PRD73-104036}. Introducing the conformal factor $\omega=1/r$ and the conformally rescaled metric $\bar g_{\mu\nu}=\omega^2g_{\mu\nu}$, we obtain the metric on the conformal boundary,
\begin{equation}
\dd\bar s_\infty^2=-g_0^2\dd t^2+\frac14(\dd\Omega_2^2+\sigma_3^2).
\end{equation}
In five dimensions, the AMD conserved charge associated with an asymptotic Killing vector $\xi$ is given by
\begin{equation}
\mathcal Q_{\rm AMD}[\xi]=-\frac{\ell}{16\pi}
\int_{S^3_\infty}\mathcal E_{\mu\nu}\xi^\mu\dd\bar\Sigma^\nu,
\end{equation}
where the electric part of the Weyl tensor is defined by
\begin{equation}
\mathcal E_{\mu\nu}=\ell^2\lim_{\omega\to0}
\omega^{-2}\bar C_{\mu\alpha\nu\beta}\bar n^\alpha\bar n^\beta,
\end{equation}
with $\bar n_\mu=\partial_\mu\omega$. Here $\dd\bar\Sigma^\nu$ is the directed surface element on the spatial section of the conformal boundary. Evaluating the relevant Weyl tensor component and substituting it into the AMD integral, we obtain the mass associated with the time-translation Killing vector $\partial_t$,
\begin{align}
M&=\mathcal Q_{\rm AMD}[\partial_t]
=-\frac{\pi}{8}\lim_{r\to\infty}r^4C_{\hat t\hat r\hat t\hat r}\notag\\
&=\frac{\pi}{4}(3m+q_1+q_2+q_3+g_0^2ma^2),\label{eq:mass}
\end{align}
where hatted indices denote components in an orthonormal frame.

The angular momentum associated with the rotational Killing vector $\partial_\psi$ can be calculated from the Komar integral,
\begin{equation}
J=\frac{1}{16\pi}\int_{S^3_\infty}\star\dd\zeta,
\end{equation}
where the one-form dual to this Killing vector is
\begin{equation}
\zeta=\frac{B}{4\widehat W^2}\left(\sigma_3-\frac{2aH}{B}\dd t\right).
\end{equation}
Substituting this one-form into the Komar integral gives
\begin{align}
J&=-\frac{\pi}{32}\lim_{r\to\infty}\frac{B^2}{r\widehat W^3}
\frac{\dd}{\dd r}\left(\frac{2aH}{B}\right)
=\frac{\pi}{4}ah_2.\label{eq:angularmomentum}
\end{align}
In terms of the azimuthal angles $\phi_1=(\psi+\varphi)/2$ and $\phi_2=(\psi-\varphi)/2$ in the two rotation planes, the angular momenta and angular velocities satisfy $J_1=J_2=J$ and $\Omega_1=\Omega_2=\Omega/2$. Hence the rotational work term in the first law reduces to $\Omega\dd J$.

Within the framework of extended black hole thermodynamics~\cite{CQG26-195011,PRD84-024037}, in which the cosmological constant is allowed to vary, we find that the thermodynamic quantities satisfy the first law
\begin{align}
\dd M=T\dd S+\Omega\dd J+\sum_{I=1}^3\Phi_I\dd Q_I
-2\Phi_4\dd Q_4+\mathcal V\dd P,\label{eq:firstlaw}
\end{align}
and the corresponding Smarr relation
\begin{align}
M=\frac32(TS+\Omega J)+\sum_{I=1}^3\Phi_IQ_I
-2\Phi_4Q_4-\mathcal{V}P.\label{eq:smarr}
\end{align}
The coefficient $-2$ multiplying the fourth electric-charge contribution reflects the normalization chosen for the fourth gauge field. These relations introduce an additional thermodynamic conjugate pair: the pressure $P=-\Lambda/(8\pi)=3g_0^2/(4\pi)$ and its conjugate thermodynamic volume
\begin{align}
\mathcal V=\frac{\pi^2}{6}\big[&3r_+^4+2(q_1+q_2+q_3)r_+^2
+q_1q_2+q_1q_3+q_2q_3\notag\\
&-q_4^2+4ma^2\big].\label{eq:volume}
\end{align}

In the ungauged limit $g_0\to0$, the mass, angular momentum, entropy, temperature, electric charges, and electric potentials reduce to those of the asymptotically flat equal-rotating four-charge black hole~\cite{2612.00769}. In the static limit $a=0$, the thermodynamic quantities reduce to those of the static four-charge AdS black hole in the corresponding charge sector~\cite{EPJC86-187}. In particular, the volume \eqref{eq:volume} reduces to the static thermodynamic volume. Having established the thermodynamic relations, we next investigate the universal entropy product relation.

\section{Universal entropy product relation}
\label{sec:entropy-product}
An intriguing property of charged rotating black holes is that the product of the areas (or entropies) associated with all their horizons is often independent of the mass, depending only on the angular momenta, electric charges, and cosmological constant~\cite{PRL106-121301,PRD88-044046}. We now investigate this property for the equal-rotating four-charge AdS black hole.

Introducing the radial variable $y=r^2$, we can factorize the cubic horizon function as
\begin{equation}
V_{g_0}(y)=g_0^2(y-y_1)(y-y_2)(y-y_3),
\end{equation}
where $y_i$ ($i=1,2,3$) are its three algebraic roots. Following Refs.~\cite{PRL106-121301,PRD88-044046}, we associate an entropy with each root by extending Eq.~\eqref{eq:entropy},
\begin{equation}
S_i=\frac{\pi^2}{2}\sqrt{B(y_i)},\qquad i=1,2,3.
\end{equation}
For physical horizons these are the corresponding Bekenstein-Hawking entropies; for the other roots they are formal analytic continuations of the entropy expression. To avoid ambiguities in the choice of square roots, we consider the square of the entropy product.

To evaluate this product, we first factorize
\begin{equation}
V_0(y)=y^2-2my+2ma^2=(y-z_1)(y-z_2),
\end{equation}
where $z_1$ and $z_2$ are the two roots of $V_0(y)=0$. Using Eq.~\eqref{eq:functions} and the two factorizations, we find
\begin{align}
\prod_{i=1}^{3}B(y_i)&=-\frac{1}{g_0^6}\prod_{i=1}^{3}V_0(y_i)
=-\frac{1}{g_0^6}B(z_1)B(z_2).
\end{align}
On the other hand, Eq.~\eqref{eq:identity} evaluated at $z_j$ gives, for nonzero $a$ and by continuity in the static limit,
\begin{equation}
B(z_j)=\frac{H^2(z_j)}{2m},\qquad j=1,2.
\end{equation}
Using the relations between the roots and coefficients of $V_0$ and the expressions for $h_0$ and $h_2$, we obtain
\begin{align}
H(z_1)H(z_2)=h_0^2-2mh_0h_2+2ma^2h_2^2\notag
=2m(\mathcal Pp_3+a^2h_2^2).
\end{align}
Consequently,
\begin{align}
(S_1S_2S_3)^2=-\frac{\pi^{12}}{64g_0^6}\big[&(p_1p_2-p_4^2)p_3
+a^2h_2^2\big]^2.
\end{align}
In terms of the physical charges and angular momentum given in Eqs.~\eqref{eq:charges} and \eqref{eq:angularmomentum}, this becomes
\begin{align}
(S_1S_2S_3)^2=-\frac{4\pi^6}{g_0^6}\big[\pi J^2
+4Q_3(Q_1Q_2-Q_4^2)\big]^2.\label{eq:entropyproduct}
\end{align}
Remarkably, this product depends only on the angular momentum, the four electric charges, and the gauge coupling constant (or, equivalently, the thermodynamic pressure), and is independent of the black hole mass. Thus the universal entropy product relation extends to the equal-rotating four-charge AdS black hole in five-dimensional $STU-W^2U$ gauged supergravity.

In particular, when the fourth electric charge vanishes, Eq.~\eqref{eq:entropyproduct} reduces to
\begin{equation}
\left.(S_1S_2S_3)^2\right|_{Q_4=0}=-\frac{4\pi^6}{g_0^6}
(\pi J^2+4Q_1Q_2Q_3)^2.
\end{equation}
This agrees with the result for the general three-charge rotating AdS black hole in Ref.~\cite{PRD88-044046} when its two angular momenta are equal. Compared with the three-charge case, the fourth charge generalizes the charge combination $Q_1Q_2Q_3$ to $Q_3(Q_1Q_2-Q_4^2)$, while leaving the form of the angular momentum and gauge coupling dependence unchanged.


\section{Extremal and BPS limits}
\label{sec:extremal-bps}
For an extremal black hole, the inner and outer horizons coincide and the Hawking temperature vanishes. The extremal horizon is thus determined by the double-root conditions
\begin{equation}
V_{g_0}(y_0)=0,\qquad \partial_y V_{g_0}(y_0)=0,
\label{eq:extdouble}
\end{equation}
where $y_0=r_0^2$ and $r_0$ is the extremal horizon radius. Under these conditions, the horizon function factorizes as
\begin{align}
V_{g_0}(y)=g_0^2(y-y_0)^2\bigg(&y+2y_0+q_1+q_2+q_3
+\frac{1}{g_0^2}\bigg).
\label{eq:extfactor}
\end{align}
Using the extremal horizon equation and Eq.~\eqref{eq:entropy}, the extremal entropy can be written as
\begin{equation}
S_{\rm ext}=\frac{\pi^2}{2g_0}\sqrt{2my_0-y_0^2-2ma^2}.
\end{equation}

We next investigate the BPS limit. Motivated by the BPS condition for the three-charge rotating AdS black hole~\cite{PRD70-081502,JHEP0717106,JHEP0919079}, we consider the mass-saturation condition, with the convention $J\geq0$,
\begin{equation}
M=Q_1+Q_2+Q_3+2g_0J.
\label{eq:bpsmass}
\end{equation}
Here we study the regular extremal solutions satisfying this condition, without independently establishing supersymmetry through Killing spinor equations. Since the two charge matrices can be simultaneously diagonalized, their eigencharge parameters can be expressed as
\begin{align}
\tilde q_i&=2m\sinh^2\delta_i,\notag\\
\tilde p_i&=2m\sinh\delta_i\cosh\delta_i,\quad i=1,2,3,
\end{align}
where $(\tilde q_1,\tilde q_2,\tilde q_3)=(\lambda_+,\lambda_-,q_3)$ and $(\tilde p_1,\tilde p_2,\tilde p_3)=(u_+,\eta u_-,p_3)$, and $\delta_i$ are signed boost parameters. Introducing $\beta_i=e^{-\delta_i}$, we define
\begin{equation}
\Upsilon=\beta_1\beta_2\beta_3,\quad
\Gamma=\sum_{i=1}^3\beta_i^2,\quad k=g_0\eta a.
\end{equation}
Substituting the mass, angular momentum, and electric charges into Eq.~\eqref{eq:bpsmass}, we obtain the factorization
\begin{align}
M-\sum_{I=1}^3Q_I-2g_0J
=\frac{\pi m}{4}(k+\Upsilon)
\left(k+\frac{\Gamma}{\Upsilon}\right).
\label{eq:bpsfactor}
\end{align}
The mass-saturation condition thus yields two possible roots, $k=-\Upsilon$ and $k=-\Gamma/\Upsilon$. However, saturation alone does not guarantee the existence of a regular extremal horizon, and the two roots must be examined separately.

For the second root, $k=-\Gamma/\Upsilon$, the inequality $\Gamma>2\beta_2\beta_3$ and the charge convention $0<\beta_1<1$ imply $k^2>4/\beta_1^2>4$. Introducing the dimensionless radial variable $z=y/m$ and $\mu=mg_0^2$, we have
\begin{align}
\frac{\partial(V_{g_0}/m^2)}{\partial z}
={}&2(z-1+k^2)
+\mu\sum_{i<j}\left(z+\frac{\tilde q_i}{m}\right)
\left(z+\frac{\tilde q_j}{m}\right).
\end{align}
For the positive radial coordinate and positive-definite seed charge sector considered here, the right-hand side is strictly positive. Hence the second root cannot give a regular extremal double root in this sector.

We therefore focus on the first root $k=-\Upsilon$. Consider the Killing vector $K=\partial_t+2g_0\partial_\psi$. Using the metric \eqref{eq:metric} and this root, its norm takes the remarkably simple perfect-square form
\begin{equation}
K^\mu K_\mu=-\frac{(y-y_*)^2}{\widehat W^2},
\label{eq:bpsnorm}
\end{equation}
where $y_*=m(2-\Gamma+\Upsilon^2)/2$. On the other hand, at the extremal horizon its norm reads
\begin{equation}
\left.K^\mu K_\mu\right|_{y=y_0}
=\frac{B_0}{4\widehat W_0^2}(\Omega_0-2g_0)^2,
\end{equation}
where the subscript $0$ denotes evaluation at the extremal horizon. Since a regular finite-area horizon requires $B_0>0$, comparison with Eq.~\eqref{eq:bpsnorm} implies $y_0=y_*$ and $\Omega_0=2g_0$. Furthermore, at $y=y_*$ the horizon function takes another perfect-square form,
\begin{equation}
\frac{\mu V_{g_0}(y_*)}{m^2}
=\frac{(\mu\mathcal D_\beta-4\Upsilon^2)^2}{8\Upsilon^2},
\label{eq:bpssquare}
\end{equation}
where $\mathcal D_\beta=\prod_{i<j}(1-\beta_i^2\beta_j^2)$. The horizon equation $V_{g_0}(y_*)=0$ therefore fixes the mass parameter, and substitution into its first derivative shows that the double-root condition is automatically satisfied. The resulting parameter relations are
\begin{align}
mg_0^2&=\frac{4\Upsilon^2}{\mathcal D_\beta},\quad g_0\eta a=-\Upsilon,\notag\\
y_0&=\frac m2(2-\Gamma+\Upsilon^2).
\label{eq:bpsparameters}
\end{align}

Substituting Eq.~\eqref{eq:bpsparameters} into the horizon entropy yields
\begin{equation}
S_{\rm BPS}=\frac{\pi^2\Upsilon^2\sqrt{\mathcal N_\beta}}{g_0^3\mathcal D_\beta},
\end{equation}
where $\mathcal N_\beta=2-\sum_{i=1}^3\beta_i^4+\Upsilon^4$. More importantly, using the physical charges and angular momentum given in Eqs.~\eqref{eq:charges} and \eqref{eq:angularmomentum}, the entropy can be expressed entirely in terms of conserved charges as
\begin{align}
S_{\rm BPS}=\frac{2\pi}{g_0}\bigg[&Q_1Q_2+Q_1Q_3+Q_2Q_3
-Q_4^2-\frac{\pi J}{2g_0}\bigg]^{1/2}.
\label{eq:bpsentropy}
\end{align}
In addition to the mass-saturation condition, the existence of a regular extremal horizon imposes a nonlinear constraint on the conserved charges,
\begin{align}
\mathscr I_3+\frac{\pi}{4}J^2
={}&\left(\mathscr I_1+\frac{\pi}{4g_0^2}\right)
\left(\mathscr I_2-\frac{\pi J}{2g_0}\right),
\label{eq:bpsconstraint}
\end{align}
where
\begin{align}
\mathscr I_1&=Q_1+Q_2+Q_3,\notag\\
\mathscr I_2&=Q_1Q_2+Q_1Q_3+Q_2Q_3-Q_4^2,\notag\\
\mathscr I_3&=Q_3(Q_1Q_2-Q_4^2).
\end{align}
When the fourth charge vanishes, these expressions take the corresponding three-charge equal-rotating BPS AdS black hole form~\cite{JHEP0717106,JHEP0919079,JHEP1019062}. Remarkably, as in the universal entropy product relation, the modification of both the BPS entropy and the nonlinear charge constraint due to the fourth charge is captured by the replacement $Q_1Q_2\to Q_1Q_2-Q_4^2$.

Finally, positivity of the mass parameter, extremal horizon radius squared, and horizon area is ensured by
\begin{equation}
\mathcal D_\beta>0,\qquad 2-\Gamma+\Upsilon^2>0,\qquad
\mathcal N_\beta>0.
\end{equation}
In the seed charge sector specified in Sec.~\ref{sec:solution}, these conditions, together with the factorization \eqref{eq:extfactor} and the monotonicity of $B$, ensure that $V_{g_0}>0$ and $B>0$ throughout the exterior of the extremal horizon. Consequently, $g^{tt}<0$ in this region, and the exterior is free of closed causal curves.
\section{Conclusions}
\label{sec:conclusions}
This work presents a systematic study of the thermodynamic properties of the equal-rotating four-charge asymptotically AdS black hole in five-dimensional $\mathcal N=2$ $STU-W^2U$ gauged supergravity. We calculate the mass, angular momentum, electric charges, temperature, entropy, and the corresponding thermodynamic conjugate quantities, and verify that these quantities satisfy the extended first law and Smarr relation. In the ungauged limit $g_0\to0$ and the static limit $a\to0$, our results reduce, respectively, to those of the asymptotically flat equal-rotating four-charge black hole and the static four-charge AdS black hole, in agreement with previous results~\cite{2612.00769,EPJC86-187}. We also establish a universal mass-independent entropy product relation, which depends only on the four electric charges, the angular momentum, and the gauge coupling constant, but not on the black hole mass. When the fourth electric charge is set to zero, this relation reduces to the known result for the equal-rotating three-charge AdS black hole. Thus, the fourth charge extends the charge dependence of the entropy product through a modified charge combination.

For extremal configurations, we determine the horizon by imposing the double-root conditions on the horizon function and obtain the corresponding extremal entropy. We further examine the BPS mass-saturation condition, which admits two parameter branches. However, only one of these branches corresponds to a regular extremal black hole with a finite-area horizon. Requiring regularity, we obtain an entropy formula expressed entirely in terms of the physical conserved charges, together with a nonlinear constraint among these charges. These results show how the fourth electric charge modifies and extends the corresponding extremal relations of the three-charge case.

Several directions for future work are worth pursuing. First, building on the thermodynamic topological classification of the static four-charge AdS black hole~\cite{EPJC86-187} and recent developments in the topological classification of black hole thermodynamics~\cite{PRL129-191101,PRD110-L081501,
PRD111-L061501,PRD112-124024,PRD107-024024,PRD107-084002,EPJC83-365,EPJC83-589,PRD108-084041,
PLB856-138919,PDU46-101617,CQG42-125007,PLB860-139163,PLB865-139482,EPJC85-828,2602.05231,JHEP0624213,
2607.07364}, it would be interesting to investigate the thermodynamic topological classification of the rotating four-charge AdS black hole studied here. Its thermodynamic phase structure, critical phenomena, and possible supercritical behavior also merit further study, in light of recent analyses of complex phase diagrams and supercriticality in AdS black hole thermodynamics~\cite{PRL136-041402,2611.05624}. Second, should a more general four-charge AdS black hole with two independent rotation parameters be constructed, its thermodynamic properties could be studied systematically, together with the corresponding entropy product relations and their possible universal features.

\begin{acknowledgments}
This work is supported by the National Natural Science Foundation of China (NSFC) under Grant Nos.~12675077, 12375053; by the China Scholarship Council (CSC); and by the Sichuan Science and Technology Program under Grant No.~2026NSFSC0021.
\end{acknowledgments}

\end{document}